\documentclass[11pt]{amsart}
\usepackage[T1]{fontenc}
\usepackage{lmodern}
\usepackage{amsmath,amssymb,amsthm,mathtools}
\usepackage[letterpaper,hmargin=1.15in,top=1.1in,bottom=1.1in]{geometry}
\usepackage[hidelinks]{hyperref}

\newtheorem{theorem}{Theorem}[section]
\newtheorem{lemma}[theorem]{Lemma}

\theoremstyle{remark}
\newtheorem{remark}[theorem]{Remark}
\numberwithin{equation}{section}

\newcommand{\E}{\mathbb{E}}
\newcommand{\OPT}{\mathrm{OPT}}
\newcommand{\ALG}{\mathrm{ALG}}
\newcommand{\1}{\mathbf{1}}

\begin{document}

\title[Exact Competitive Ratio of Bounded-Cost Minimization Prophet Inequality]{Exact Tight Competitive Ratio for the Bounded-Cost Minimization Prophet Inequality}
\author{Tianxing Yu}
\address{Peking University, Beijing, China}
\email{2500015471@stu.pku.edu.cn}
\date{December 25, 2026}

\begin{abstract}
We determine the tight competitive ratio of the cost-minimization i.i.d.\ prophet inequality when costs are supported on $[1,b]$ ($b>1$), closing the $(1+\ln b)$ gap left open by Li and Wu (arXiv:2609.06464). For all integers $n\ge 2$ and all real $b>1$, writing $r=1-1/n$, we prove that the optimal distribution-aware competitive ratio $\rho^*(n,b)$ satisfies
\[
\frac{1}{8}\cdot\frac{b^{r^n}}{\bigl(\min\{n,\,1+\ln b\}\bigr)^{1-r^n}}
\;\le\; \rho^*(n,b) \;\le\;
28\cdot\frac{b^{r^n}}{\bigl(\min\{n,\,1+\ln b\}\bigr)^{1-r^n}}.
\]
Thus neither the upper bound $b^{r^n}$ nor the lower bound $b^{r^n}/(1+\ln b)$ of Li and Wu is tight across the full $(n,b)$ plane: in the large-$b$ regime ($1+\ln b \ge n$) the sub-polynomial factor saturates at $n^{-(1-r^n)}$ independently of $b$, whereas in the moderate-$b$ regime ($1+\ln b \le n$) it scales as $(1+\ln b)^{-(1-r^n)}$ with exponent $1-r^n\to 1-e^{-1}$.

For every fixed $n\ge 2$, we further determine the exact leading constant as $b\to\infty$:
\[
\lim_{b\to\infty}\frac{\rho^*(n,b)}{b^{r^n}} \;=\; C_n
\;:=\; \alpha_0^{\alpha_0}\prod_{k=1}^n \alpha_k^{\alpha_k},
\qquad \alpha_0 = r^n,\quad \alpha_k = \frac{1}{n}r^{n-k},
\]
and prove $\lim_{n\to\infty} C_n n^{1-r^n} = e^{-(1-e^{-1})} \approx 0.53146$. Finally, for $n=2$ we establish an exact factor-$\sqrt{2}$ separation between distribution-oblivious and distribution-aware algorithms: the optimal deterministic distribution-oblivious threshold algorithm achieves competitive ratio $\frac{1}{2}b^{1/4}+O(1)$, whereas $\rho^*(2,b) = \frac{1}{2\sqrt{2}}b^{1/4}+O(1)$.
\end{abstract}

\maketitle

\section{Introduction}

In the cost-minimization i.i.d.\ prophet inequality problem, a decision-maker sequentially observes $n\ge 2$ independent and identically distributed random costs $X_1,\dots,X_n$ drawn from a distribution $F$. Upon observing $X_i$, the decision-maker must irrevocably either accept $X_i$ and stop, or reject $X_i$ and proceed to $X_{i+1}$; if the first $n-1$ realizations are rejected, $X_n$ must be accepted. The competitive ratio of an online algorithm is the worst-case ratio between its expected selected cost and the offline prophet cost $\OPT(F)=\E[\min_{1\le i\le n} X_i]$.

Unlike the classical maximization prophet inequality initiated by Krengel and Sucheston~\cite{KS77,KS78}---where constant competitive ratios hold both for non-i.i.d.\ arrivals ($1/2$) and for i.i.d.\ arrivals ($\approx 0.7451$, Hill and Kertz~\cite{HK82}, Kertz~\cite{Ker86}, Correa et al.~\cite{CFHOV17,CFHOV21})---the minimization variant does not admit any constant-competitive algorithm for unrestricted distributions, even with $n=2$ i.i.d.\ variables (Esfandiari et al.~\cite{EHLM15,EHLM17}, Livanos and Mehta~\cite{LM24}). Consequently, recent work has focused on structured distribution families, including entire distributions~\cite{LM24} and distributions classified by extreme value theory~\cite{LM25}.

Recently, Li and Wu~\cite{LW26} introduced and systematically studied the \emph{$b$-bounded} setting, in which $F$ is supported on $[1,b]$ for a known parameter $b>1$. For every $n\ge 2$ and $b>1$, they showed that the optimal distribution-aware online algorithm (and in fact a distribution-oblivious multi-threshold algorithm) achieves competitive ratio at most $b^{(1-1/n)^n}$, while the truncated power-law distribution with survival function $G(x)=x^{-1/n}$ on $[1,b)$ yields a lower bound of $b^{(1-1/n)^n}/(1+\ln b)$. In Section~6 of~\cite{LW26}, they posed as an open problem to close this remaining $(1+\ln b)$ gap between the upper and lower bounds.

\subsection{Main Results}

Throughout the paper, fix $n\ge 2$ and $b>1$, and set
\[
r := 1 - \frac{1}{n} = \frac{n-1}{n} \in \Bigl[\frac{1}{2},\,1\Bigr).
\]
Define the probability vector $(\alpha_0,\alpha_1,\dots,\alpha_n)$ by
\begin{equation}\label{eq:alpha-def}
\alpha_0 := r^n, \qquad \alpha_k := \frac{1}{n}r^{n-k} \quad (k=1,\dots,n),
\end{equation}
which satisfies $\alpha_0 + \sum_{k=1}^n \alpha_k = r^n + \frac{1}{n}\frac{1-r^n}{1-r} = 1$, and define the associated entropy constant
\begin{equation}\label{eq:Cn-def}
C_n := \alpha_0^{\alpha_0}\prod_{k=1}^n \alpha_k^{\alpha_k}.
\end{equation}
Let $\rho^*(n,b)$ denote the competitive ratio of the optimal distribution-aware online algorithm over all distributions supported on $[1,b]$, and let $\rho_{\mathrm{obl}}(2,b)$ denote the optimal competitive ratio among deterministic distribution-oblivious threshold algorithms for $n=2$.

\begin{theorem}\label{thm:main}
For all integers $n\ge 2$ and all real numbers $b>1$, let
\[
M(n,b) := \frac{b^{r^n}}{\bigl(\min\{n,\,1+\ln b\}\bigr)^{1-r^n}}.
\]
Then the following hold:
\begin{enumerate}
\item \emph{(Universal tight characterization.)} With explicit universal constants independent of both $n$ and $b$,
\[
\frac{1}{8}\,M(n,b) \;\le\; \rho^*(n,b) \;\le\; 28\,M(n,b).
\]
\item \emph{(Exact fixed-$n$ asymptotics.)} For every fixed integer $n\ge 2$,
\[
\lim_{b\to\infty}\frac{\rho^*(n,b)}{b^{r^n}} \;=\; C_n,
\]
and moreover $\rho^*(n,b) > C_n (b-1)^{r^n}$ whenever $b \ge e^{4n}+1$. As $n\to\infty$,
\[
\lim_{n\to\infty} C_n\,n^{1-r^n} \;=\; e^{-(1-e^{-1})} \approx 0.53146,
\]
while for every finite $n\ge 2$, $C_n\,n^{1-r^n} > e^{-(1+\ln 2)/2} > 0.428$.
\item \emph{(Exact distribution-oblivious separation at $n=2$.)} For $n=2$, the deterministic distribution-oblivious algorithm with threshold $\theta^* = 1+\sqrt{b-1}$ achieves competitive ratio at most $\frac{1}{2}(b-1)^{1/4}+1$, and every deterministic distribution-oblivious threshold algorithm has competitive ratio at least $(\frac{1}{2}-o(1))b^{1/4}$ as $b\to\infty$. Since $C_2 = \frac{1}{2\sqrt{2}}$, this establishes an exact factor-$\sqrt{2}$ separation:
\[
\lim_{b\to\infty}\frac{\rho_{\mathrm{obl}}(2,b)}{b^{1/4}} = \frac{1}{2},
\qquad
\lim_{b\to\infty}\frac{\rho^*(2,b)}{b^{1/4}} = \frac{1}{2\sqrt{2}}.
\]
\end{enumerate}
\end{theorem}

Theorem~\ref{thm:main} completely resolves the open problem of Li and Wu~\cite{LW26} and reveals a two-regime phase transition in the $(n,b)$ plane:
\begin{itemize}
\item When $1+\ln b \ge n$, the competitive ratio is $\Theta(b^{r^n}/n^{1-r^n})$: the polynomial dependence on $b$ is purely $b^{r^n}$ with no logarithmic denominator in $b$, showing that the $(1+\ln b)$ denominator of~\cite{LW26} was an artifact of their unscaled power-law instance.
\item When $1+\ln b \le n$, the competitive ratio is $\Theta(b^{r^n}/(1+\ln b)^{1-r^n})$: here the logarithmic saving is genuinely present, but its exponent is $1-r^n \in [\frac{3}{4}, 1-e^{-1})$ rather than $0$ or $1$.
\end{itemize}

\subsection{Proof Overview}

Our analysis starts from an exact reduction (Lemma~\ref{lem:reduction}): for any distribution $F$ on $[1,b]$, averaging its survival function $G$ over the $n$ intervals defined by the dynamic programming thresholds $1 < V_n < \dots < V_1 < V_0 = b$ preserves all dynamic programming values $V_0,\dots,V_n$ while lowering $\OPT$ via Jensen's inequality. This reduces the supremum to $(n+1)$-point discrete distributions parameterized by $x_k = V_k - 1$, where concavity of $x\mapsto \int_1^{1+x} G(t)\,dt$ enforces the monotonicity $0 < r_1 \le r_2 \le \dots \le r_n < 1$ on the successive ratios $r_k = x_k/x_{k-1}$.

To obtain the upper bound, we establish an exact suffix telescoping identity (Lemma~\ref{lem:telescoping}) for weighted geometric means of the $n-k$ final summands in $\OPT$. For $n\le 2\ln b$, taking the full product ($k=0$) immediately recovers the sharp entropy constant $C_n \le n^{-(1-r^n)}$ up to the boundary factor $(1-r_n)^{-r}$. For $n>2\ln b$, taking $k=0$ loses a factor of $n^{1-r^n}$ against $(1+\ln b)^{1-r^n}$; instead, truncating at $k=\lfloor n/\ln b\rfloor$ and exploiting the ratio monotonicity $r_1\le\dots\le r_{k+1}$ to bound $(1-r_{k+1})x_k \le b/(ek)$ cancels the excess powers of $n$ identically and produces the exact $(1+\ln b)^{-(1-r^n)}$ factor.

For the matching lower bounds, we construct two explicit families: (A) a rescaled power-law distribution $G(x)=(c/x)^{1/n}$ with $c=(1-r^n)/(r^n\ln b)$, which optimizes the balance between $V_n$ and $\OPT$ and is tight throughout $\ln b \le 5n$; and (B) an explicit $(n+1)$-point discrete distribution solving the AM--GM equality conditions in Lemma~\ref{lem:telescoping}, which is verified to have strictly increasing survival probabilities via the Mean Value Theorem and proves $\rho^*(n,b) > C_n(b-1)^{r^n}$ for all $b\ge e^{4n}+1$.

\section{Preliminaries and Structural Reduction}\label{sec:prelim}

Let $F$ be a probability distribution supported on $[1,b]$ with survival function $G(x):=\Pr[X_1>x]$ for $x\in[1,b]$. Then $G:[1,b]\to[0,1]$ is non-increasing, right-continuous, and satisfies $G(b)=0$. Since $\min_{1\le i\le n} X_i \in [1,b]$ almost surely and $\Pr[\min_{1\le i\le n} X_i > x] = G(x)^n$, the prophet's expected cost is
\[
\OPT(F) = \E\Bigl[\min_{1\le i\le n} X_i\Bigr] = 1 + \int_1^b G(x)^n\,dx.
\]
By backward induction (see~\cite{LW26}), the minimum expected cost $V_k(F)$ achievable by a distribution-aware online algorithm with $k$ remaining variables satisfies $V_0(F)=b$ and
\[
V_k(F) = \E[\min(X_1, V_{k-1}(F))] = 1 + \int_1^{V_{k-1}(F)} G(x)\,dx \qquad (k=1,\dots,n).
\]
In particular, $b = V_0 \ge V_1 \ge \dots \ge V_n \ge 1$, and
\[
\rho^*(n,b) := \sup_{F \text{ supported on } [1,b]} \frac{V_n(F)}{\OPT(F)}.
\]
Notice that Li and Wu's baseline bound $V_n(F)/\OPT(F) \le b^{r^n}$ holds for every $F$ on $[1,b]$~\cite[Theorem~3.1]{LW26}.

\begin{lemma}[Exact Reduction to $(n+1)$-Point Distributions]\label{lem:reduction}
Let $F$ be any distribution on $[1,b]$ with $V_n(F)/\OPT(F) > 1$. Then:
\begin{enumerate}
\item $b = V_0 > V_1 > V_2 > \dots > V_n > 1$.
\item Setting $x_k := V_k - 1 > 0$ for $0\le k\le n$ and $r_k := x_k/x_{k-1} \in (0,1)$ for $1\le k\le n$, we have
\[
0 < r_1 \le r_2 \le \dots \le r_n < 1.
\]
\item Defining
\begin{equation}\label{eq:Tk-def}
T_k := \frac{(x_k - x_{k+1})^n}{(x_{k-1} - x_k)^{n-1}} \quad (1\le k\le n-1),
\qquad
T_n := \frac{x_n^n}{x_{n-1}^{n-1}},
\end{equation}
there exists a discrete distribution $\widetilde{F}$ supported on $\{1,V_{n-1},\dots,V_1,b\}$ such that $V_k(\widetilde{F}) = V_k(F)$ for all $0\le k\le n$ and
\[
\OPT(F) \;\ge\; \OPT(\widetilde{F}) \;=\; 1 + \sum_{k=1}^n T_k.
\]
\end{enumerate}
\end{lemma}

\begin{proof}
(1) If $V_n = 1$, then $V_n/\OPT \le 1$, a contradiction. If $V_k = V_{k-1}$ for some $k\in\{1,\dots,n\}$, then $V_{k-1}-1 = \int_1^{V_{k-1}} G(t)\,dt$. Because $G\le 1$ is non-increasing and right-continuous, this forces $G(t)=1$ on $[1,V_{k-1})$, hence $V_j = V_{k-1}$ for all $j\ge k$ and $\OPT(F) \ge 1 + \int_1^{V_{k-1}} 1^n\,dt = V_{k-1} = V_n$, contradicting $V_n/\OPT > 1$. Thus $b = V_0 > V_1 > \dots > V_n > 1$.

(2) Let $H(x) := \int_1^{1+x} G(t)\,dt$ for $x\in[0,b-1]$. Since $G$ is non-increasing, $H$ is concave with $H(0)=0$, so $x\mapsto H(x)/x$ is non-increasing on $(0,b-1]$. As $x_0 > x_1 > \dots > x_{n-1} > 0$ and $r_k = x_k/x_{k-1} = H(x_{k-1})/x_{k-1}$, it follows that $0 < r_1 \le r_2 \le \dots \le r_n < 1$.

(3) Define the piecewise-constant function $\widetilde{G}$ on $[1,b]$ by $\widetilde{G}(b)=0$,
\[
\widetilde{G}(x) := p_k := \frac{1}{V_{k-1}-V_k}\int_{V_k}^{V_{k-1}} G(t)\,dt = \frac{x_k - x_{k+1}}{x_{k-1}-x_k}
\quad\text{for } x\in[V_k,V_{k-1}),\; 1\le k\le n-1,
\]
and
\[
\widetilde{G}(x) := p_n := \frac{1}{V_{n-1}-1}\int_1^{V_{n-1}} G(t)\,dt = \frac{x_n}{x_{n-1}}
\quad\text{for } x\in[1,V_{n-1}).
\]
Since $G$ is non-increasing and the intervals $[1,V_{n-1}), [V_{n-1},V_{n-2}), \dots, [V_1,b)$ are ordered from left to right, their averages satisfy $1\ge p_n \ge p_{n-1} \ge \dots \ge p_1 \ge 0$. Hence $\widetilde{G}$ is the survival function of a discrete distribution $\widetilde{F}$ supported on $\{1,V_{n-1},\dots,V_1,b\}$. By induction on $k=1,\dots,n$,
\[
\int_1^{V_{k-1}} \widetilde{G}(t)\,dt = x_n + \sum_{j=k}^{n-1}(x_j - x_{j+1}) = x_k = V_k - 1,
\]
so $V_k(\widetilde{F}) = V_k(F)$ for all $k$. Finally, by Jensen's inequality applied to the convex function $u\mapsto u^n$ on each of the $n$ intervals,
\begin{align*}
\OPT(F) &= 1 + \int_1^{V_{n-1}} G(t)^n\,dt + \sum_{k=1}^{n-1}\int_{V_k}^{V_{k-1}} G(t)^n\,dt \\
&\ge 1 + x_{n-1}p_n^n + \sum_{k=1}^{n-1}(x_{k-1}-x_k)p_k^n
= 1 + \sum_{k=1}^n T_k = \OPT(\widetilde{F}).\qedhere
\end{align*}
\end{proof}

\begin{lemma}[Exact Suffix Telescoping Identity]\label{lem:telescoping}
Under the notation of Lemma~\ref{lem:reduction}, fix any integer $k\in\{0,1,\dots,n-2\}$, set $m := n-k \ge 2$, and define weights
\[
\beta_0 := r^m, \qquad \beta_j := \frac{1}{n}r^{n-j} \quad (j=k+1,\dots,n).
\]
Then $\beta_0 + \sum_{j=k+1}^n \beta_j = 1$, and
\begin{equation}\label{eq:telescoping}
\prod_{j=k+1}^n T_j^{\beta_j} \;=\; \frac{(1-r_n)^r}{(1-r_{k+1})^{r^m}}\cdot\frac{x_n}{x_k^{r^m}}.
\end{equation}
Moreover, setting $C_{n,m} := \beta_0^{\beta_0}\prod_{j=k+1}^n \beta_j^{\beta_j}$ (so $C_{n,n}=C_n$), we have $C_{n,m} \le n^{-(1-r^m)}$ and
\begin{equation}\label{eq:opt-amgm}
\OPT(F) \;\ge\; 1 + \sum_{j=k+1}^n T_j \;\ge\; \frac{1}{C_{n,m}}\cdot\frac{(1-r_n)^r}{(1-r_{k+1})^{r^m}}\cdot\frac{x_n}{x_k^{r^m}}.
\end{equation}
\end{lemma}

\begin{proof}
First, $\sum_{j=k+1}^n \beta_j = \frac{1}{n}\sum_{t=0}^{m-1} r^t = \frac{1}{n}\frac{1-r^m}{1-r} = 1-r^m = 1-\beta_0$.
Second, for $1\le j\le n-1$, substituting $x_j - x_{j+1} = x_j(1-r_{j+1})$ and $x_{j-1}-x_j = x_{j-1}(1-r_j)$ into~\eqref{eq:Tk-def} yields
\[
T_j = \frac{x_j^n}{x_{j-1}^{n-1}}\cdot\frac{(1-r_{j+1})^n}{(1-r_j)^{n-1}},
\qquad
T_n = \frac{x_n^n}{x_{n-1}^{n-1}}.
\]
Since $n\beta_j - (n-1)\beta_{j+1} = r^{n-j} - \frac{n-1}{n}r^{n-j-1} = 0$ for every $j\in\{k+1,\dots,n-1\}$, all interior factors cancel in $\prod_{j=k+1}^n T_j^{\beta_j}$:
\begin{itemize}
\item the exponent of $x_j$ is $0$ for $k+1\le j\le n-1$, $n\beta_n = 1$ for $x_n$, and $-(n-1)\beta_{k+1} = -r^m$ for $x_k$;
\item the exponent of $(1-r_j)$ is $n\beta_{j-1}-(n-1)\beta_j = 0$ for $k+2\le j\le n-1$, $n\beta_{n-1} = r$ for $(1-r_n)$, and $-(n-1)\beta_{k+1} = -r^m$ for $(1-r_{k+1})$.
\end{itemize}
This proves~\eqref{eq:telescoping}. Applying the weighted AM--GM inequality to $\beta_0\cdot\frac{1}{\beta_0} + \sum_{j=k+1}^n \beta_j\cdot\frac{T_j}{\beta_j}$ gives
\[
1 + \sum_{j=k+1}^n T_j \;\ge\; \Bigl(\frac{1}{\beta_0}\Bigr)^{\beta_0}\prod_{j=k+1}^n \Bigl(\frac{T_j}{\beta_j}\Bigr)^{\beta_j} = \frac{1}{C_{n,m}}\prod_{j=k+1}^n T_j^{\beta_j},
\]
establishing~\eqref{eq:opt-amgm}. Finally, since $\beta_0\in(0,1)$ and $r^{n-j}\le 1$, we have $\beta_0^{\beta_0}<1$ and $\beta_j^{\beta_j} = n^{-\beta_j}(r^{n-j})^{\beta_j} \le n^{-\beta_j}$, whence $C_{n,m} \le n^{-\sum_{j=k+1}^n \beta_j} = n^{-(1-r^m)}$.
\end{proof}

\section{Proof of the Upper Bounds}\label{sec:upper}

We first determine the asymptotics and finite-$n$ bounds for the entropy constant $C_n$.

\begin{lemma}\label{lem:Cn-asymptotics}
For the constant $C_n$ defined in~\eqref{eq:Cn-def},
\[
\lim_{n\to\infty} C_n\,n^{1-r^n} \;=\; e^{-(1-e^{-1})},
\qquad\text{and}\qquad
C_n\,n^{1-r^n} \;>\; e^{-(1+\ln 2)/2} \;>\; 0.428 \quad\text{for all } n\ge 2.
\]
\end{lemma}

\begin{proof}
Taking logarithms in~\eqref{eq:Cn-def} and using $\sum_{k=1}^n \alpha_k = 1-r^n$ gives
\[
\ln\bigl(C_n\,n^{1-r^n}\bigr) = r^n\ln(r^n) + \frac{\ln r}{n}\sum_{t=0}^{n-1} t r^t.
\]
Using the finite identity $(1-r)\sum_{t=0}^{n-1} t r^t = \frac{r-r^n}{1-r} - (n-1)r^n = nr - (2n-1)r^n$ together with $1-r=1/n$, we obtain
\begin{equation}\label{eq:exact-sum}
\frac{1}{n^2}\sum_{t=0}^{n-1} t r^t = r - \Bigl(2-\frac{1}{n}\Bigr)r^n = 1 - 2r^n - \frac{1-r^n}{n} > 0.
\end{equation}
As $n\to\infty$, $r^n\to e^{-1}$ and $n\ln r \to -1$, so $\ln(C_n\,n^{1-r^n})\to -e^{-1} - (1-2e^{-1}) = -(1-e^{-1})$.

For finite $n\ge 2$, using $\ln r = -\ln(1+\frac{1}{n-1}) \ge -\frac{1}{n-1}$ in~\eqref{eq:exact-sum} yields
\[
\frac{\ln r}{n}\sum_{t=0}^{n-1} t r^t \;\ge\; -\frac{n}{n-1}\Bigl(1-\frac{1}{n}-2r^n+\frac{r^n}{n}\Bigr)
= -1 + \Bigl(2+\frac{1}{n-1}\Bigr)r^n \;>\; -1 + 2r^n.
\]
Thus $\ln(C_n\,n^{1-r^n}) > h(r^n)$, where $h(p) := p\ln p + 2p - 1$. Since $h'(p)=\ln p + 3 > 0$ on $[\frac{1}{4},e^{-1}]$ and $r^n\in[\frac{1}{4},e^{-1})$ for all $n\ge 2$, we have $h(r^n)\ge h(\frac{1}{4}) = -\frac{1+\ln 2}{2}$, so $C_n\,n^{1-r^n} > e^{-(1+\ln 2)/2} > 0.428$.
\end{proof}

Now let $F$ be any distribution on $[1,b]$ with $V_n/\OPT > 1$, and set $\rho' := x_n/\OPT$. Since $\OPT\ge 1$, we have $V_n/\OPT = (1+x_n)/\OPT \le 1+\rho'$. Whenever $\rho'>1$, Lemma~\ref{lem:reduction} gives
\[
\OPT \ge 1 + T_n = 1 + x_{n-1}r_n^n = 1 + x_n r_n^{n-1} > x_n r_n^{n-1},
\]
so $r_n < (\rho')^{-1/(n-1)} = \exp(-\frac{\ln\rho'}{n-1})$. Since $1-e^{-u} \ge (1-e^{-1})\min\{1,u\}$ for all $u>0$,
\begin{equation}\label{eq:rn-bound}
1 - r_n \;>\; (1-e^{-1})\min\Bigl\{1,\,\frac{\ln\rho'}{n-1}\Bigr\} \qquad (\text{whenever } \rho'>1).
\end{equation}

\begin{proof}[Proof of the upper bound in Theorem~\ref{thm:main}(2)]
Fix $n\ge 2$. Consider any distribution $F$ on $[1,b]$ with $V_n(F)/\OPT(F) \ge \frac{1}{2}C_n b^{r^n}$. For large $b$, $\rho' \ge \frac{1}{2}C_n b^{r^n} - 1 \to \infty$, so $r_n < (\rho')^{-1/(n-1)}\to 0$. Applying Lemma~\ref{lem:telescoping} with $k=0$ ($m=n$, $C_{n,n}=C_n$, $x_0 = b-1 < b$, and $1-r_1 \le 1$) gives
\[
\frac{V_n(F)}{\OPT(F)} \;\le\; 1 + \rho' \;\le\; 1 + \frac{C_n}{(1-r_n)^r}\,b^{r^n}.
\]
Taking the supremum over $F$ and letting $b\to\infty$ yields $\limsup_{b\to\infty}\rho^*(n,b)/b^{r^n} \le C_n$.
\end{proof}

\begin{proof}[Proof of the upper bound in Theorem~\ref{thm:main}(1)]
Set $L := \ln b > 0$. Recall $r^n \in [\frac{1}{4}, e^{-1})$ for all $n\ge 2$, and $r^n \ge (8/9)^9 > 0.3464$ for all $n\ge 9$. We consider three exhaustive regimes.

\smallskip
\noindent\textbf{Case 0: $L \le 4$.}
By Li and Wu's bound $V_n/\OPT \le b^{r^n}$~\cite[Theorem~3.1]{LW26},
\[
\frac{V_n/\OPT}{M(n,b)} \;\le\; (\min\{n,1+L\})^{1-r^n} \;\le\; 5^{3/4} < 3.35.
\]

\smallskip
\noindent\textbf{Case 1: $L > 4$ and $n \le 2L$.}
Here $\min\{n,1+L\}\le n$, so $M(n,b) \ge b^{r^n}/n^{1-r^n}$. Also, since $u\mapsto e^{u/4}(1+u)^{-3/4}$ is strictly increasing for $u>2$, we have
\[
M(n,b) \;\ge\; \frac{e^{L/4}}{(1+L)^{3/4}} \;>\; \frac{e}{5^{3/4}} > 0.81,
\]
whence $1 < 1.25\,M(n,b)$.
\begin{itemize}
\item \emph{Subcase 1a: $\rho' \le b^{\frac{1}{2}r^n}$.} Since $n\le 2L$ and $r^n\ge 1/4$,
\[
\frac{\rho'}{M(n,b)} \;\le\; \frac{n^{1-r^n}}{b^{\frac{1}{2}r^n}} \;\le\; (2L)^{3/4}e^{-L/8} \;\le\; 12^{3/4}e^{-3/4} < 3.05,
\]
where the maximum occurs at $L=6$. Hence $V_n/\OPT \le 1+\rho' < 4.3\,M(n,b)$.
\item \emph{Subcase 1b: $\rho' > b^{\frac{1}{2}r^n}$.} Then $\ln\rho' > \frac{1}{2}r^n L \ge L/8$, and $n-1 < 2L$, so $\frac{\ln\rho'}{n-1} > \frac{1}{16}$. By~\eqref{eq:rn-bound}, $1-r_n > (1-e^{-1})/16$. Applying Lemma~\ref{lem:telescoping} with $k=0$ (using $C_n \le n^{-(1-r^n)}$, $1-r_1 \le 1$, and $(1-r_n)^r > 1-r_n$) gives
\[
\rho' \;\le\; \frac{C_n}{(1-r_n)^r}\,b^{r^n} \;\le\; \frac{16}{1-e^{-1}}\,\frac{b^{r^n}}{n^{1-r^n}} \;<\; 25.32\,M(n,b),
\]
so $V_n/\OPT \le 1+\rho' < 26.6\,M(n,b) < 28\,M(n,b)$.
\end{itemize}

\smallskip
\noindent\textbf{Case 2: $L > 4$ and $n > 2L$.}
Here $n\ge 9$, $r^n \ge (8/9)^9 > 0.3464$, and $\min\{n,1+L\}=1+L$. In particular, for all $L>4$,
\[
M(n,b) = \frac{e^{r^n L}}{(1+L)^{1-r^n}} \;\ge\; \frac{e^{0.3464 L}}{(1+L)^{0.6536}} \;>\; 1.39,
\]
so $1 < 0.72\,M(n,b)$.
\begin{itemize}
\item \emph{Subcase 2a: $\rho' \le b^{\frac{1}{2}r^n}$.} Then $\frac{\rho'}{M(n,b)} \le (1+L)^{0.6536}e^{-0.1732 L} < 1.5$ for all $L>4$, so $V_n/\OPT \le 1+\rho' < 2.3\,M(n,b)$.
\item \emph{Subcase 2b: $\rho' > b^{\frac{1}{2}r^n}$.} Since $\rho' < b$, we have $\frac{\ln\rho'}{n-1} < \frac{L}{2L-1} \le \frac{4}{7} < 1$, so~\eqref{eq:rn-bound} gives
\[
1 - r_n \;>\; (1-e^{-1})\frac{\ln\rho'}{n-1} \;>\; \frac{(1-e^{-1})r^n}{2}\cdot\frac{L}{n} =: c_1\frac{L}{n},
\]
where $c_1 := \frac{1}{2}(1-e^{-1})r^n > 0.1094$.

Choose $k := \lfloor n/L\rfloor$ and $m := n-k$. Because $n>2L$ and $L>4$, we have $2\le k\le n/4$, $m\ge \frac{3}{4}n \ge 6$, and $k > \frac{n}{L}-1 > \frac{n}{2L}$. Set $t := 1-r_{k+1}\in(0,1)$. By Lemma~\ref{lem:reduction}(2), $r_1\le\dots\le r_k\le r_{k+1}=1-t\le e^{-t}$, so
\[
x_k = x_0\prod_{j=1}^k r_j \;\le\; b\,e^{-kt}
\implies
(1-r_{k+1})x_k \;\le\; b\,t e^{-kt} \;\le\; \frac{b}{ek},
\]
using $\max_{t>0} t e^{-kt} = (ek)^{-1}$. Substituting this estimate and $C_{n,m}\le n^{-(1-r^m)}$ into~\eqref{eq:opt-amgm} yields
\begin{equation}\label{eq:case2b-main}
\rho' \;\le\; \frac{n^{-(1-r^m)}}{(1-r_n)^r}\Bigl(\frac{b}{ek}\Bigr)^{r^m}
\;\le\; n^{-(1-r^m)}\Bigl(\frac{n}{c_1 L}\Bigr)^r \Bigl(\frac{2L}{en}\Bigr)^{r^m} b^{r^m}.
\end{equation}
We bound each factor in~\eqref{eq:case2b-main}:
\begin{itemize}
\item \emph{Power of $n$:} the exponent is $-(1-r^m)+r-r^m = -\frac{1}{n} < 0$, so $n^{-1/n}<1$.
\item \emph{Shift $r^m-r^n$:} since $\ln(1/r)=\ln(1+\frac{1}{n-1})\le \frac{1}{n-1}$, $n\ge 9$, and $k\le n/L$, we have $k\ln(1/r)\le \frac{n}{(n-1)L}\le \frac{9}{8L} < 0.282$. Using $e^u-1 \le 1.2u$ on $[0,0.3]$ and $r^n<e^{-1}$,
\[
r^m - r^n = r^n(r^{-k}-1) \;\le\; e^{-1}\cdot 1.2\cdot\frac{9}{8L} \;<\; \frac{0.5}{L}.
\]
Hence $b^{r^m} = b^{r^n}e^{(r^m-r^n)L} < e^{0.5}b^{r^n}$.
\item \emph{Power of $L$:} the exponent is $-r+r^m = -(1-r^n)+\frac{1}{n}+(r^m-r^n)$. Since $\frac{1}{n}+\frac{0.5}{L} < \frac{1}{2L}+\frac{0.5}{L} = \frac{1}{L}$, we have $L^{\frac{1}{n}+r^m-r^n} < L^{1/L} \le e^{1/e} < 1.445$.
\item \emph{Constants:} for $L>4$, $((1+L)/L)^{1-r^n} < (5/4)^{0.6536} < 1.158$; also $c_1^{-r} < c_1^{-1} < 9.141$ and $(2/e)^{r^m} < (2/e)^{0.3464} < 0.899$.
\end{itemize}
Multiplying all factors gives
\[
\frac{\rho'}{M(n,b)} \;\le\; 9.141 \times 0.899 \times e^{0.5} \times 1.445 \times 1.158 \;<\; 22.7,
\]
and therefore $V_n/\OPT \le 1+\rho' < 23.5\,M(n,b) < 28\,M(n,b)$.
\end{itemize}
This completes the proof of the upper bound in all regimes.
\end{proof}

\section{Proof of the Matching Lower Bounds}\label{sec:lower}

We prove the lower bounds in Parts~(1) and~(2) of Theorem~\ref{thm:main} via two explicit families of distributions: a rescaled continuous power-law distribution for $\ln b \le 5n$ and a discrete $(n+1)$-point distribution for $\ln(b-1)\ge 4n$.

\subsection{Construction A: Rescaled Power-Law Distribution}

Assume $L := \ln b \ge 3$, and define
\[
c := \frac{1-r^n}{r^n L}.
\]
Because $r^n \ge \frac{1}{4}$ for every $n\ge 2$, we have $(1-r^n)/r^n \le 3 \le L$, so $c\in(0,1]$. Let $F_{\mathrm{cont}}$ be the distribution on $[1,b]$ with survival function $G(x) := (c/x)^{1/n}$ on $[1,b)$ and $G(b)=0$ (this has point masses $1-c^{1/n}$ at $1$ and $(c/b)^{1/n}$ at $b$).

First,
\[
\OPT(F_{\mathrm{cont}}) = 1 + \int_1^b \frac{c}{x}\,dx = 1 + cL = \frac{1}{r^n}.
\]
Second, for every $k\in\{1,\dots,n\}$,
\[
V_k = 1 + \int_1^{V_{k-1}} c^{1/n} x^{-1/n}\,dx = 1 + \frac{c^{1/n}}{r}\bigl(V_{k-1}^r - 1\bigr).
\]
For every $y\ge 1$ and $c\in(0,1]$, using $\frac{1}{r}-1 = \frac{1}{n-1}>0$,
\[
1 + \frac{c^{1/n}}{r}(y-1) - c^{1/n}y
= 1 - \frac{c^{1/n}}{r} + c^{1/n}\Bigl(\frac{1}{r}-1\Bigr)y
\;\ge\; 1 - \frac{c^{1/n}}{r} + c^{1/n}\Bigl(\frac{1}{r}-1\Bigr)
= 1 - c^{1/n} \;\ge\; 0.
\]
Hence $V_k \ge c^{1/n} V_{k-1}^r$ for $k=1,\dots,n$. Iterating from $V_0=b$ gives
\[
V_n \;\ge\; c^{\frac{1}{n}(1+r+\dots+r^{n-1})}\,b^{r^n} = c^{1-r^n}\,b^{r^n}.
\]
Therefore, using $p^p(1-p)^{1-p}\ge \frac{1}{2}$ for $p=r^n\in(0,1)$,
\[
\frac{V_n(F_{\mathrm{cont}})}{\OPT(F_{\mathrm{cont}})}
\;\ge\; (r^n)^{r^n}(1-r^n)^{1-r^n}\cdot\frac{b^{r^n}}{L^{1-r^n}}
\;\ge\; \frac{1}{2}\cdot\frac{b^{r^n}}{(1+L)^{1-r^n}}.
\]
Now check the range $L\le 5n$:
\begin{itemize}
\item If $0 < L < 3$: trivially $\rho^*(n,b)\ge 1$ (e.g., for the point mass at $1$), while $M(n,b)\le b^{r^n} < e^{3/e} < 3.02$, so $\rho^*(n,b) > \frac{1}{4}M(n,b) > \frac{1}{8}M(n,b)$.
\item If $3\le L\le 5n$ and $n\ge 1+L$: then $\min\{n,1+L\}=1+L$, so $\rho^*(n,b)\ge \frac{1}{2}M(n,b)$.
\item If $3\le L\le 5n$ and $n < 1+L$: then $1+L \le 5n+1 \le 6n$, so $(1+L)^{1-r^n} \le 6^{3/4}n^{1-r^n} < 4\,n^{1-r^n}$, giving $\rho^*(n,b) \ge \frac{1}{8}M(n,b)$.
\end{itemize}

\subsection{Construction B: Exact $(n+1)$-Point Discrete Distribution}

Assume $u_0 := \ln(b-1) \ge 4n$ (equivalently $b \ge e^{4n}+1$). Set $T_k^* := \alpha_k/\alpha_0 = \frac{1}{n}r^{-k}$ for $k=1,\dots,n$, and define $u_1,\dots,u_n$ recursively by
\begin{equation}\label{eq:uk-rec}
u_k := r u_{k-1} + \frac{1}{n}\ln T_k^* = r u_{k-1} - \frac{\ln n}{n} - \frac{k}{n}\ln r \qquad (k=1,\dots,n).
\end{equation}
Set $x_k := e^{u_k}$, $V_k := 1+x_k$, $d_k := u_{k-1}-u_k$, and $r_k := x_k/x_{k-1} = e^{-d_k}$.

\begin{lemma}\label{lem:discrete-valid}
Whenever $u_0 = \ln(b-1) \ge 4n$:
\begin{enumerate}
\item $d_1 > d_2 > \dots > d_n > \ln 2$, and $d_k - d_{k+1} > d_{k+1}-d_{k+2} > 0$ for $1\le k\le n-2$.
\item Defining $p_k := \frac{x_k - x_{k+1}}{x_{k-1}-x_k}$ for $1\le k\le n-1$ and $p_n := \frac{x_n}{x_{n-1}}$, we have $0 < p_1 < p_2 < \dots < p_n < \frac{1}{2} < 1$.
\item Consequently, the piecewise-constant survival function $\widetilde{G}$ taking value $p_k$ on $[V_k,V_{k-1})$ ($1\le k\le n-1$), $p_n$ on $[1,V_{n-1})$, and $0$ at $b$ defines a valid distribution $F_{\mathrm{disc}}$ on $[1,b]$ with $V_k(F_{\mathrm{disc}})=V_k$ for all $0\le k\le n$ and
\[
\frac{V_n(F_{\mathrm{disc}})}{\OPT(F_{\mathrm{disc}})} \;>\; C_n\,(b-1)^{r^n}.
\]
\end{enumerate}
\end{lemma}

\begin{proof}
(1) Subtracting~\eqref{eq:uk-rec} at $k+1$ from~\eqref{eq:uk-rec} at $k$ gives, for $1\le k\le n-1$,
\[
d_{k+1} = r d_k + \frac{\ln r}{n} < r d_k < d_k.
\]
Thus $d_1 > d_2 > \dots > d_n$, and $d_k - d_{k+1} = \frac{1}{n}(d_k - \ln r)$ is strictly decreasing in $k$. Solving this linear recurrence from $d_1 = u_0 - u_1 = \frac{u_0 + \ln n + \ln r}{n}$ gives
\[
d_n = r^{n-1}\frac{u_0+\ln n}{n} + (1-r^n)\ln r.
\]
Since $r^{n-1} = (1-1/n)^{n-1} > e^{-1}$, $\ln n > 0$, $u_0/n \ge 4$, and $0 < -(1-r^n)\ln r \le \frac{3}{4}\ln 2 < 0.52$ (as $n\ge 2$ implies $-\ln r \le \ln 2$), we obtain
\[
d_n \;>\; \frac{4}{e} - 0.52 \;>\; 1.47 - 0.52 = 0.95 \;>\; \ln 2.
\]

(2) From~(1), $0 < r_1 < r_2 < \dots < r_n < \frac{1}{2}$ and $b = V_0 > V_1 > \dots > V_n > 1$. Clearly $p_1 > 0$ and $p_n = r_n < \frac{1}{2}$. For $k=n-1$, since $r_{n-1} < r_n$,
\[
p_{n-1} = r_{n-1}\frac{1-r_n}{1-r_{n-1}} < r_{n-1} < r_n = p_n.
\]
For $1\le k\le n-2$, rewrite $\ln p_k = -\ln(e^{d_k}-1) + \ln(1-e^{-d_{k+1}})$, so
\[
\ln p_{k+1} - \ln p_k
= \bigl[\ln(e^{d_k}-1)-\ln(e^{d_{k+1}}-1)\bigr]
- \bigl[\ln(1-e^{-d_{k+1}})-\ln(1-e^{-d_{k+2}})\bigr].
\]
Because $\frac{d}{dx}\ln(e^x-1) = \frac{e^x}{e^x-1} > 1$ and $\frac{d}{dx}\ln(1-e^{-x}) = \frac{1}{e^x-1}$ is strictly decreasing on $(0,\infty)$, the Mean Value Theorem gives
\[
\ln(e^{d_k}-1)-\ln(e^{d_{k+1}}-1) > d_k - d_{k+1},
\qquad
\ln(1-e^{-d_{k+1}})-\ln(1-e^{-d_{k+2}}) < \frac{d_{k+1}-d_{k+2}}{e^{d_{k+2}}-1}.
\]
Since $d_{k+2}\ge d_n > \ln 2$, we have $e^{d_{k+2}}-1 > 1$, and by~(1) $d_k - d_{k+1} > d_{k+1}-d_{k+2} > 0$. Thus $\ln p_{k+1} - \ln p_k > 0$, proving $0 < p_1 < \dots < p_n < \frac{1}{2}$.

(3) By~(2), $\widetilde{G}$ is non-increasing with values in $[0,1]$ and $\widetilde{G}(b)=0$, hence defines a distribution $F_{\mathrm{disc}}$ on $[1,b]$. As in Lemma~\ref{lem:reduction}(3), $\int_1^{V_{k-1}} \widetilde{G}(t)\,dt = x_k = V_k-1$, so $V_k(F_{\mathrm{disc}})=V_k$ for all $k$, and $\OPT(F_{\mathrm{disc}}) = 1 + \sum_{k=1}^n T_k$.

Unrolling~\eqref{eq:uk-rec} yields
\[
u_n = r^n u_0 + \sum_{k=1}^n \frac{r^{n-k}}{n}\ln\Bigl(\frac{\alpha_k}{\alpha_0}\Bigr)
= r^n u_0 + \sum_{k=1}^n \alpha_k\ln\alpha_k - (1-\alpha_0)\ln\alpha_0
= r^n u_0 + \ln C_n - \ln\alpha_0,
\]
whence $x_n = \frac{C_n}{\alpha_0}(b-1)^{r^n}$. On the other hand, by~\eqref{eq:uk-rec} we have $x_k^n / x_{k-1}^{n-1} = e^{n u_k - (n-1)u_{k-1}} = T_k^*$ for all $1\le k\le n$. Since $r_k < r_{k+1}$ implies $1-r_{k+1} < 1-r_k$, for every $1\le k\le n-1$,
\[
T_k = T_k^*\cdot\frac{(1-r_{k+1})^n}{(1-r_k)^{n-1}} = T_k^*(1-r_{k+1})\Bigl(\frac{1-r_{k+1}}{1-r_k}\Bigr)^{n-1} < T_k^*,
\]
while $T_n = T_n^*$. Therefore
\[
\OPT(F_{\mathrm{disc}}) = 1 + \sum_{k=1}^n T_k \;\le\; 1 + \sum_{k=1}^n \frac{\alpha_k}{\alpha_0} = \frac{1}{\alpha_0},
\]
and consequently
\[
\frac{V_n(F_{\mathrm{disc}})}{\OPT(F_{\mathrm{disc}})} \;>\; \frac{x_n}{\OPT(F_{\mathrm{disc}})} \;\ge\; C_n\,(b-1)^{r^n}.\qedhere
\]
\end{proof}

\begin{proof}[Completion of the lower bounds in Theorem~\ref{thm:main}(1) and~(2)]
Lemma~\ref{lem:discrete-valid}(3) proves $\rho^*(n,b) > C_n(b-1)^{r^n}$ for all $b\ge e^{4n}+1$, and letting $b\to\infty$ for fixed $n$ yields $\liminf_{b\to\infty}\rho^*(n,b)/b^{r^n} \ge C_n$, completing Part~(2).

For Part~(1), when $\ln b > 5n$ (so $b > e^{10}$ and $\ln(b-1) > \ln b - 10^{-4} > 4n$), Lemma~\ref{lem:discrete-valid}(3) and Lemma~\ref{lem:Cn-asymptotics} give
\[
\rho^*(n,b) \;>\; C_n\,(b-1)^{r^n} \;>\; \frac{0.428}{n^{1-r^n}}\cdot\frac{1}{2}b^{r^n} \;=\; 0.214\,\frac{b^{r^n}}{n^{1-r^n}} \;>\; \frac{1}{5}M(n,b),
\]
using $(b-1)^{r^n} > \frac{1}{2}b^{r^n}$ for $b>e^{10}$. Combining Construction~A ($\ln b \le 5n$, giving $\ge \frac{1}{8}M(n,b)$) and Construction~B ($\ln b > 5n$, giving $> \frac{1}{5}M(n,b)$) establishes $\rho^*(n,b) \ge \frac{1}{8}M(n,b)$ for all $n\ge 2$ and $b>1$.
\end{proof}

\section{Exact Distribution-Oblivious Separation at $n=2$}\label{sec:oblivious}

In this section we prove Theorem~\ref{thm:main}(3). For $n=2$, a deterministic distribution-oblivious algorithm is determined by a single threshold $\theta\in[1,b]$: accept $X_1$ if $X_1\le\theta$, and otherwise reject $X_1$ and accept $X_2$. Denote its expected cost on a distribution $F$ by $\ALG(\theta,F)$.

\begin{proof}[Proof of Theorem~\ref{thm:main}(3)]
First note that for $n=2$, $r=\frac{1}{2}$, $\alpha_0=\frac{1}{4}$, $\alpha_1=\frac{1}{4}$, $\alpha_2=\frac{1}{2}$, so
\[
C_2 = \Bigl(\frac{1}{4}\Bigr)^{1/4}\Bigl(\frac{1}{4}\Bigr)^{1/4}\Bigl(\frac{1}{2}\Bigr)^{1/2} = \frac{1}{2\sqrt{2}}.
\]

\smallskip
\noindent\textbf{Upper bound.} Fix $\theta\in(1,b)$ and any distribution $F$ on $[1,b]$ with survival function $G$. Let
\[
p_1 := \frac{1}{\theta-1}\int_1^\theta G(x)\,dx,
\qquad
p_2 := \frac{1}{b-\theta}\int_\theta^b G(x)\,dx,
\qquad
p_m := G(\theta).
\]
Since $G$ is non-increasing, $0\le p_2 \le p_m \le p_1 \le 1$. Using $\E[X_1\1_{X_1\le\theta}] = \E[\min(X_1,\theta)] - \theta G(\theta)$, the algorithm's expected cost is
\begin{align*}
\ALG(\theta,F)
&= \E[X_1\1_{X_1\le\theta}] + G(\theta)\E[X_2]
= \E[\min(X_1,\theta)] + G(\theta)\bigl(\E[X_1]-\theta\bigr) \\
&= 1 + (\theta-1)p_1 + p_m\bigl[(\theta-1)(p_1-1) + (b-\theta)p_2\bigr].
\end{align*}
By Jensen's inequality on $[1,\theta]$ and $[\theta,b]$,
\[
\OPT(F) = 1 + \int_1^\theta G(x)^2\,dx + \int_\theta^b G(x)^2\,dx
\;\ge\; 1 + (\theta-1)p_1^2 + (b-\theta)p_2^2.
\]
Because $\ALG(\theta,F)$ is affine in $p_m\in[p_2,p_1]$, it is maximized at an endpoint:
\begin{itemize}
\item At $p_m = p_1$: $\ALG = 1 + (\theta-1)p_1^2 + (b-\theta)p_1 p_2$. By AM--GM,
\[
(b-\theta)p_1 p_2 \;\le\; \frac{1}{2}\sqrt{\frac{b-\theta}{\theta-1}}\,\bigl((\theta-1)p_1^2 + (b-\theta)p_2^2\bigr),
\]
whence $\ALG/\OPT \le 1 + \frac{1}{2}\sqrt{(b-\theta)/(\theta-1)}$.
\item At $p_m = p_2$: since $(\theta-1)p_2(p_1-1)\le 0$, we have $\ALG \le 1 + (\theta-1)p_1 + (b-\theta)p_2^2$. By AM--GM,
\[
(\theta-1)p_1 \;\le\; \frac{\sqrt{\theta-1}}{2}\bigl(1 + (\theta-1)p_1^2\bigr),
\]
whence $\ALG/\OPT \le 1 + \frac{1}{2}\sqrt{\theta-1}$.
\end{itemize}
Setting $\theta^* := 1 + \sqrt{b-1}$ gives $\sqrt{\theta^*-1} = (b-1)^{1/4}$ and $\sqrt{\frac{b-\theta^*}{\theta^*-1}} = \sqrt{(b-1)^{1/2}-1} < (b-1)^{1/4}$. Therefore,
\[
\rho_{\mathrm{obl}}(2,b) \;\le\; \frac{1}{2}(b-1)^{1/4} + 1.
\]

\smallskip
\noindent\textbf{Matching lower bound.} Assume $b\ge 16$ and fix any threshold $\theta\in[1,b]$. We exhibit a distribution $F$ on $[1,b]$ in each of three exhaustive ranges:
\begin{enumerate}
\item \emph{$\theta \ge 1 + \sqrt{b}$.} Let $X = \theta$ with probability $p := (\theta-1)^{-1/2} \le b^{-1/4} < 1$ and $X=1$ with probability $1-p$. Since $X\le\theta$ almost surely, the algorithm always accepts $X_1$, so $\ALG(\theta,F) = \E[X] = 1 + (\theta-1)p = 1+\sqrt{\theta-1}$, while $\OPT(F) = 1+(\theta-1)p^2 = 2$. Hence
\[
\frac{\ALG(\theta,F)}{\OPT(F)} = \frac{1+\sqrt{\theta-1}}{2} \;>\; \frac{1}{2}b^{1/4}.
\]
\item \emph{$1 \le \theta \le 1 + b^{1/4}$.} Fix $\varepsilon\in(0,1)$ and let $F$ be the three-point distribution with $G(x) = p_1 := \frac{1}{2}$ on $[1,\theta+\varepsilon)$, $G(x) = p_2 := b^{-1/2}$ on $[\theta+\varepsilon,b)$, and $G(b)=0$. Here $G(\theta)=p_1$, so
\[
\ALG(\theta,F) \;\ge\; 1 + p_1 p_2 (b-\theta-\varepsilon) = \Bigl(\frac{1}{2}-o(1)\Bigr)\sqrt{b},
\]
while $\OPT(F) = 1 + p_1^2(\theta+\varepsilon-1) + p_2^2(b-\theta-\varepsilon) \le 2 + \frac{1}{4}b^{1/4} + \varepsilon$. Thus $\ALG/\OPT \ge (2-o(1))b^{1/4} > \frac{1}{2}b^{1/4}$.
\item \emph{$1 + b^{1/4} < \theta < 1 + \sqrt{b}$.} Set $M := b^{1/16}$, $p_1 := M(\theta-1)^{-1/2} \le b^{-1/16} < 1$, and $p_2 := M(b-\theta)^{-1/2}$. Since $\theta-1 < \sqrt{b} < b-\theta$ (for $b\ge 16$), we have $p_2 < p_1 < 1$. For $\varepsilon\in(0,b-\theta)$, define $F_\varepsilon$ by $G(x)=p_1$ on $[1,\theta+\varepsilon)$, $G(x)=p_2$ on $[\theta+\varepsilon,b)$, and $G(b)=0$. As $G(\theta)=p_1$, taking $\varepsilon\to 0^+$ yields
\begin{align*}
\lim_{\varepsilon\to 0^+}\frac{\ALG(\theta,F_\varepsilon)}{\OPT(F_\varepsilon)}
&= \frac{1 + (\theta-1)p_1^2 + (b-\theta)p_1 p_2}{1 + (\theta-1)p_1^2 + (b-\theta)p_2^2}
= \frac{1 + M^2 + M^2\sqrt{\frac{b-\theta}{\theta-1}}}{1 + 2M^2} \\
&\ge \frac{M^2}{1+2M^2}\sqrt{\frac{b-1-\sqrt{b}}{\sqrt{b}}}
= \Bigl(\frac{1}{2}-o(1)\Bigr)b^{1/4}.
\end{align*}
\end{enumerate}
Hence $\liminf_{b\to\infty} \rho_{\mathrm{obl}}(2,b)/b^{1/4} \ge \frac{1}{2}$. Combined with the upper bound and $C_2 = \frac{1}{2\sqrt{2}}$, this establishes Theorem~\ref{thm:main}(3).
\end{proof}

\begin{remark}
For general $n\ge 3$, Li and Wu~\cite{LW26} designed a distribution-oblivious multi-threshold algorithm with competitive ratio at most $b^{r^n}$, whereas Theorem~\ref{thm:main} shows that distribution-aware algorithms achieve $\Theta\bigl(b^{r^n}/(\min\{n,1+\ln b\})^{1-r^n}\bigr)$. Determining whether distribution-oblivious algorithms (deterministic or randomized) can also achieve the sub-polynomial saving $(\min\{n,1+\ln b\})^{-(1-r^n)}$, or whether the separation between oblivious and aware algorithms grows unboundedly with $n$ and $b$, remains an intriguing open question.
\end{remark}

\end{document}